\documentclass[11pt,a4paper]{article}
\usepackage[T1]{fontenc}
\usepackage{lmodern}
\usepackage[margin=0.90in]{geometry}
\usepackage{amsmath,amssymb,amsthm,mathtools}
\usepackage{microtype}
\usepackage{authblk}
\usepackage{xcolor}
\usepackage[colorlinks=true,linkcolor=blue!55!black,citecolor=blue!55!black,urlcolor=blue!55!black]{hyperref}
\usepackage{enumitem}
\setlist[itemize]{leftmargin=*,itemsep=2pt,topsep=3pt}
\newtheorem{proposition}{Proposition}
\newcommand{\dd}{\mathrm d}
\newcommand{\EE}{\mathbb E}
\newcommand{\QQ}{\mathbb Q}
\newcommand{\PP}{\mathbb P}

\newcommand{\FF}{\mathcal F}
\newcommand{\tr}{\operatorname{tr}}
\title{Stochastic Complex Coordinates and the Quantum Projection Postulate\\[5pt]
\large Nonrelativistic and Relativistic Formulations}
\author[1]{Partha Ghose}
\author[2]{Aniruddha Chakraborty}
\affil[1]{Tagore Centre for Natural Sciences and Philosophy, Kolkata, India\\
\href{mailto:partha.ghose@gmail.com}{\texttt{partha.ghose@gmail.com}}}
\affil[2]{Indian Institute of Technology Mandi, Himachal Pradesh, India\\
\href{mailto:achakraborty@iitmandi.ac.in}{\texttt{achakraborty@iitmandi.ac.in}}}
\date{}

\begin{document}
\maketitle

\begin{abstract}
In the von Neumann description of measurement, a unitary interaction
correlates a quantum system with distinct apparatus states, while a
separate projection postulate describes the occurrence of one recorded
outcome. Our motivation is to explain this definite outcome without
introducing an independent collapse dynamics, while retaining the
established quantum probabilities and requiring unitary evolution of
the complete closed system--apparatus combination. We hypothesize that
only the imaginary components of its complexified wave-function
arguments are stochastic, subject to preservation of total quantum
probability; the real position and momentum arguments are not
assigned stochastic trajectories. Since arbitrary observables can in principle be correlated
with pointer positions, we examine imaginary stochastic displacements
of the pointer's conjugate momentum argument. A compensated Gaussian
weighting and an explicitly specified physical record law yield
consistent record probabilities and asymptotic selection of one stable,
distinguishable pointer channel with its Born probability. We first
establish this result nonrelativistically and then construct an
idealized relativistic extension with a detector four-velocity,
Lorentz-covariant imaginary spacetime fluctuations, and scalar channel
weights. In both models, asymptotic outcome selection is attributed to a
physically realized stochastic record, without imposing a separate
instantaneous projection law.
\end{abstract}

\section{Introduction and physical hypothesis}\label{sec:introduction}
The von Neumann interaction correlates a quantum system prepared in a
superposition of eigenstates of the measured observable with different
apparatus states. Unitary evolution produces an entangled superposition
of possible records, while the conventional projection postulate
specifies the state conditional on one observed result
\cite{vonNeumann1932}. We ask whether the same observed result can
emerge through probability-preserving stochastic complexification,
without an independent dynamical projection law.

The hypothesis concerns the complete system--apparatus wave
function: \emph{only the imaginary components of its wave-function arguments
are assumed to be stochastic, constrained by the preservation of
quantum probabilities}. No stochastic real-space particle trajectories are
introduced. This distinguishes the proposal from Nelson's stochastic
mechanics, in which particle positions diffuse in real configuration
space \cite{Nelson1966}. Random measurement outcomes are, of course,
retained. We take individual stochastic imaginary-coordinate histories
to be physically realized and to become associated with observable
records through the measuring interaction.

The unitary Schr\"odinger evolution of the \emph{complete closed}
system--apparatus combination is retained as fundamental, including
during measurement. The record-dependent Gaussian weighting developed
below describes a \emph{conditional} state, rather than a modification
of the ordinary Hamiltonian or an independent instantaneous collapse.
Our goal is to reproduce the observable predictions of quantum
mechanics, while giving a different physical account of definite
outcomes. The results established here apply only to idealized, stable
pointer channels.

We focus on position readout because an arbitrary measurable
observable can, in principle, be correlated by a suitable interaction
with distinguishable spatial positions of a pointer, as in a
Stern--Gerlach arrangement. Consequently we examine the imaginary
component of the \emph{momentum argument conjugate to the pointer
position}. This is a choice of readout variable, not a restriction
of the universal complexification hypothesis to pointer momentum.
The nonrelativistic formulation is developed first, followed by a
Lorentz-covariant construction for an apparatus with a specified
four-velocity.

\section{Nonrelativistic formulation}\label{sec:nonrelativistic}

\subsection{The von Neumann system--apparatus state}
\label{nr:sec:vn}
Let $\hat A$ be the system observable to be measured, with
mutually orthogonal eigenstates $|a\rangle$ and eigenvalues $a$:
$\hat A|a\rangle=a|a\rangle$. The initial system state is
$|\psi\rangle=\sum_a c_a|a\rangle$, with
$\sum_a|c_a|^2=1$.
Let $\hat Q$ denote the apparatus pointer-position operator and
$\hat P$ its canonically conjugate momentum operator. In the
pointer-position representation,
$\hat P=-i\hbar\,\partial/\partial Q$ and
$[\hat Q,\hat P]=i\hbar$; here $Q$ without a hat is the
pointer-position variable. The conventional von Neumann interaction is
\begin{equation}\label{nr:eq:hint}
 \hat H_{\mathrm{int}}(t)=g(t)\,\hat A\otimes\hat P.
\end{equation}
If $G=\int g(t)\,\dd t$, the interaction displaces the initial
pointer packet $\varphi_0(Q)$ by $q_a=Ga$ for each eigenvalue $a$:
\begin{equation}\label{nr:eq:entangled}
 |\Psi\rangle=\sum_a c_a|a\rangle|\varphi_a\rangle,
 \qquad \varphi_a(Q)=\varphi_0(Q-q_a).
\end{equation}
We assume the packets have effectively disjoint macroscopic regions
$R_a$ in pointer space. Their precise shapes are irrelevant, so long
as they are normalized, distinguishable, and stable for the duration
of the readout. No collapse is involved in obtaining
Eq.~\eqref{nr:eq:entangled}; it follows from the unitary interaction.

The problem is now very specific: how does an experiment in which
Eq.~\eqref{nr:eq:entangled} is the joint state produce one registered
pointer region $R_a$, rather than the entire superposition?

\subsection{Stochastic complexification of pointer momentum}
\label{nr:sec:stochastic}
To distinguish \emph{pointer positions}, we work in the pointer's
\emph{momentum representation}. With the convention
\begin{equation}\label{nr:eq:fourier}
 \widehat\varphi_a(P)=\frac{1}{\sqrt{2\pi\hbar}}
 \int_{\mathbb R}e^{-iPQ/\hbar}\varphi_a(Q)\,\dd Q,
\end{equation}
analytic continuation of the momentum argument gives
\begin{equation}\label{nr:eq:translation}
 \widehat\varphi_a(P+i\eta)
 =\frac{1}{\sqrt{2\pi\hbar}}
 \int_{\mathbb R}e^{-iPQ/\hbar}
 e^{\eta Q/\hbar}\varphi_a(Q)\,\dd Q.
\end{equation}
Thus an imaginary momentum displacement multiplies the pointer
amplitude at $Q$ by a \emph{real} factor $e^{\eta Q/\hbar}$.
It changes relative magnitudes, whereas an ordinary real momentum
translation changes only phases in this representation.

Let $\eta_t=\sigma B_t$ under an auxiliary reference Wiener law
$\QQ$, where $\EE_{\QQ}[B_t]=0$ and
$\EE_{\QQ}[B_t^2]=t$. The direct exponential weighting does not
preserve total quantum probability. Our central admissibility
requirement fixes its Gaussian compensation:
\begin{equation}\label{nr:eq:Mt}
 \boxed{\quad
 M_t(\eta)=\exp\!\left(\frac{\eta\hat Q}{\hbar}
                  -\frac{\sigma^2t\hat Q^2}{\hbar^2}\right).
 \quad}
\end{equation}
Here $\hat Q$ is the pointer-position operator, acting by
multiplication in the pointer-position representation. Gaussian averaging gives
\begin{equation}\label{nr:eq:completeness}
 \boxed{\quad
 \EE_{\QQ}\bigl[M_t(\eta_t)^\dagger M_t(\eta_t)\bigr]=I.
 \quad}
\end{equation}
Hence the sum of probabilities over all possible histories is one.
Equation~\eqref{nr:eq:completeness} does \emph{not} require every
individual history to preserve the norm. A short derivation is given
in Appendix~\ref{nr:app:statistics}.

Applied to the state~\eqref{nr:eq:entangled}, the filter produces the
unnormalized conditional state
\begin{equation}\label{nr:eq:weighted}
 \widetilde\Psi_t(Q)
 =\sum_a c_a|a\rangle
 e^{\eta_t Q/\hbar-\sigma^2tQ^2/\hbar^2}
 \varphi_a(Q).
\end{equation}
For a very narrow pointer packet centred at $q_a$, its branch
is weighted approximately by the single factor
\begin{equation}\label{nr:eq:branch-factor}
 f_a(t)=\exp\!\left(\frac{\eta_t q_a}{\hbar}
             -\frac{\sigma^2t q_a^2}{\hbar^2}\right).
\end{equation}
This makes the mechanism transparent: the common stochastic record
amplifies some branches relative to others. Equation~\eqref{nr:eq:weighted}
retains the actual packet shapes and is used in the proof below.
No term has been deleted. In an individual history the
corresponding conditional state is obtained by ordinary
normalization, $\Psi_t=\widetilde\Psi_t/
\|\widetilde\Psi_t\|$, not by applying a projector.

We refer to $M_t(\eta)$ as a \emph{localization filter}
because it assigns a Gaussian weight to the
different pointer positions. As the observation
time increases, this weighting becomes
progressively narrower, causing the normalized
conditional state to localize around a particular
pointer position.

\subsection{Asymptotic selection of a pointer channel}
\label{nr:sec:selection}
We now explain how a stochastic record is assigned a physical
probability, how that record changes the probabilities of the
apparatus channels, and why one channel becomes certain in the ideal
long-time limit. It is important to distinguish three things: (i)
the \emph{reference law} for the Wiener process, (ii) the
\emph{physical law} for the observed record, and (iii) the probabilities
of the different pointer channels \emph{conditional on that record}.

\paragraph{Step 1. The reference stochastic process and its weights:}
Under the reference probability law $\QQ$, the imaginary momentum
displacement is $\eta_t=\sigma B_t$, where $B_t$ is a standard
Wiener process. Let $\FF_t$ denote all information carried by its
history up to time $t$; explicitly, $\FF_t$ is generated by the
values $\eta_s$ for $0\leq s\leq t$. The initial pointer-position
probability density, obtained from the joint state in
Eq.~\eqref{nr:eq:entangled}, is
\begin{equation}\label{nr:eq:initial-density}
 \pi_0(Q)=\sum_a |c_a|^2|\varphi_a(Q)|^2,
 \qquad \int_{\mathbb R}\pi_0(Q)\,\dd Q=1.
\end{equation}
The cross terms vanish because the system eigenstates $|a\rangle$
are orthogonal. For a given history $\eta_t$, the state
\eqref{nr:eq:weighted} is unnormalized. Its squared norm is
\begin{equation}\label{nr:eq:norm-explicit}
 \begin{split}
 N_t&=\int_{\mathbb R}
       \|\widetilde\Psi_t(Q)\|_{\rm sys}^2\,\dd Q\\
    &=\int_{\mathbb R}\pi_0(Q)
       \exp\!\left(\frac{2\eta_tQ}{\hbar}
             -\frac{2\sigma^2tQ^2}{\hbar^2}\right)\dd Q.
 \end{split}
\end{equation}
Thus $N_t$ is a \emph{weight attached to a record history}; it is
not required to be one for each particular history. At $t=0$,
$N_0=1$.

\paragraph{Step 2. Why the weight preserves total probability:}
For each fixed pointer position $Q$, put
\begin{equation}\label{nr:eq:weight-martingale}
 W_t(Q)=\exp\!\left(\frac{2\sigma Q}{\hbar}B_t
                   -\frac{2\sigma^2Q^2}{\hbar^2}t\right).
\end{equation}
The second term in the exponent is essential. For $s<t$, the
increment $B_t-B_s$ is independent of $\FF_s$ and is Gaussian
with mean zero and variance $t-s$. Its exponential average gives
\begin{equation}\label{nr:eq:martingale-fixed}
 \begin{split}
 \EE_{\QQ}[W_t(Q)\mid\FF_s]
 &=W_s(Q)\,\EE_{\QQ}\!\left[
 e^{\frac{2\sigma Q}{\hbar}(B_t-B_s)
   -\frac{2\sigma^2Q^2}{\hbar^2}(t-s)}\right]\\
 &=W_s(Q).
 \end{split}
\end{equation}
To see the last equality explicitly, put
$Z=B_t-B_s$ and $\alpha=2\sigma Q/\hbar$.
Since $Z$ is Gaussian with mean zero and
variance $t-s$, we have
\[
\mathbb E_{\mathbb Q}[e^{\alpha Z}]
=\exp\left(\frac{\alpha^2(t-s)}{2}\right)
=\exp\left(
\frac{2\sigma^2Q^2}{\hbar^2}(t-s)
\right).
\]
This exactly cancels the compensating factor
$\exp[-2\sigma^2Q^2(t-s)/\hbar^2]$
in Eq.~\eqref{nr:eq:martingale-fixed}, leaving $W_s(Q)$.
This is the \emph{martingale property}:
the expected future weight, given the record already obtained,
equals its present weight. Since
$N_t=\int_{\mathbb R}\pi_0(Q)W_t(Q)\,\dd Q$,
integrating the identity over pointer positions gives
\begin{equation}\label{nr:eq:martingale-total}
 \EE_{\QQ}[N_t\mid\FF_s]
 =\int_{\mathbb R}\pi_0(Q)W_s(Q)\,\dd Q
 =N_s,\qquad \EE_{\QQ}[N_t]=1.
\end{equation}

\paragraph{Step 3. From reference probabilities to physical record probabilities:}
The reference law $\QQ$ is a convenient mathematical description
of the noise; it is not yet the law assigned to actual apparatus
records. We specify the latter, denoted by $\PP_{\Psi_0}$, by
using the squared norm $N_t$ as the probability weight. For any
event $E$ determined by the record up to time $t$, we set
\begin{equation}\label{nr:eq:event-probability}
 \PP_{\Psi_0}(E)=\EE_{\QQ}[\mathbf 1_E N_t],
 \qquad E\in\FF_t,
\end{equation}
where $\mathbf 1_E$ equals one if the record belongs to $E$
and zero otherwise. Equivalently, in the standard notation for
changing probability laws,
\begin{equation}\label{nr:eq:physical-law}
 \boxed{\quad
 \left.\frac{\dd\PP_{\Psi_0}}{\dd\QQ}\right|_{\FF_t}=N_t.
 \quad}
\end{equation}
The derivative here is simply the factor by which the physical
probability of each possible record is weighted relative to its
reference probability. By Eq.~\eqref{nr:eq:martingale-total},
$\PP_{\Psi_0}$ assigns total probability one and gives consistent
probabilities to the same earlier event $E\in\FF_s$ whether it is
evaluated at time $s$ or at any later time $t$. Indeed, for
$E\in\FF_s$ and $s\leq t$, the martingale identity gives
\begin{equation}\label{nr:eq:record-consistency}
 \EE_{\QQ}[\mathbf 1_E N_t]
 =\EE_{\QQ}\!\left[\mathbf 1_E
       \EE_{\QQ}[N_t\mid\FF_s]\right]
 =\EE_{\QQ}[\mathbf 1_E N_s].
\end{equation}
This norm-weighted assignment is the \emph{physical record rule of
the proposed model}. Probability preservation makes the rule
consistent, but does not determine it uniquely from normalization
alone. Nothing in its definition assumes that a branch has already
collapsed.

\paragraph{Step 4. Channel probabilities once a record is known:}
For one realized record, the conditional quantum state is the
normalized state
\begin{equation}\label{nr:eq:normalized-state}
 \Psi_t(Q)=\frac{\widetilde\Psi_t(Q)}{\sqrt{N_t}}.
\end{equation}
Because the pointer packets are supported in distinct regions
$R_a$, the probability that this record corresponds to channel $a$
is the squared norm of the part supported in $R_a$:
\begin{equation}\label{nr:eq:pa}
 p_a(t)=\frac{|c_a|^2\displaystyle\int_{R_a}
 |\varphi_a(Q)|^2
 e^{2\eta_t Q/\hbar-2\sigma^2tQ^2/\hbar^2}\,\dd Q}
 {\displaystyle\sum_b|c_b|^2\int_{R_b}
 |\varphi_b(Q)|^2
 e^{2\eta_t Q/\hbar-2\sigma^2tQ^2/\hbar^2}\,\dd Q}.
\end{equation}
The numerator is the weight of channel $a$; the denominator is
the sum of the weights of all channels, namely $N_t$. These
$p_a(t)$ sum to one for every record. For the narrow packets
considered after Eq.~\eqref{nr:eq:weighted}, the same expression
reduces approximately to
\begin{equation}\label{nr:eq:pa-narrow}
 p_a(t)\simeq\frac{|c_a|^2 f_a(t)^2}
 {\sum_b|c_b|^2 f_b(t)^2}.
\end{equation}
At a finite time several channels may still have nonzero
conditional probabilities. No branch has been deleted by hand.
Nevertheless, averaging over all physical records preserves each
channel's original Born weight:
\begin{equation}\label{nr:eq:finite-born-weight}
 \EE_{\PP_{\Psi_0}}[p_a(t)]
 =\EE_{\QQ}[N_t p_a(t)]=|c_a|^2.
\end{equation}
The last equality follows by integrating the numerator of
Eq.~\eqref{nr:eq:pa} over the reference noise and using
$\EE_{\QQ}[W_t(Q)]=1$ for every $Q$.

For a particularly simple illustration, consider two narrow,
well-separated pointer packets near $q_+=q$ and $q_-=-q$,
with $q>0$. Since the channel probabilities are proportional
to the squares of the amplitude weights in
Eq.~\eqref{nr:eq:branch-factor}, taking their
ratio for $q_+=q$ and $q_-=-q$ gives 

\begin{equation}\label{nr:eq:two-channel-ratio}
 \frac{p_+(t)}{p_-(t)}\simeq
 \frac{|c_+|^2}{|c_-|^2}
 \exp\!\left(\frac{4q\eta_t}{\hbar}\right).
\end{equation}
A sufficiently positive record favours the first channel;
a sufficiently negative one favours the second. The next two
steps explain why the physical record law eventually makes one
of these alternatives overwhelmingly likely.

\paragraph{Step 5. What the physical record law looks like:}
The normal Gaussian density of $\eta_t$ under $\QQ$ is
$\exp[-\eta^2/(2\sigma^2t)]/\sqrt{2\pi\sigma^2t}$.
Multiplying it by the weight associated with a fixed pointer
position $Q$ and completing the square gives
\begin{equation}\label{nr:eq:record-density-conditional}
 \begin{split}
 &\frac{e^{-\eta^2/(2\sigma^2t)}}{\sqrt{2\pi\sigma^2t}}
 e^{2\eta Q/\hbar-2\sigma^2tQ^2/\hbar^2}\\
 &\qquad=\frac{1}{\sqrt{2\pi\sigma^2t}}
 \exp\!\left[-\frac{(\eta-2\sigma^2tQ/\hbar)^2}
                     {2\sigma^2t}\right].
 \end{split}
\end{equation}
Thus the \emph{physical} record density is a mixture of Gaussians:
for each possible pointer position $Q$, its record is centred at
$2\sigma^2tQ/\hbar$ with variance $\sigma^2t$, and these
Gaussians are mixed with weights $\pi_0(Q)\,\dd Q$.

This has a useful equivalent statistical description. First draw
an \emph{auxiliary} random variable $X$ with the initial pointer
density,
\begin{equation}\label{nr:eq:prior}
 \Pr(X\in\dd Q)=\pi_0(Q)\,\dd Q.
\end{equation}
Then, conditional on that value, generate a record according to
\begin{equation}\label{nr:eq:record-model}
 \eta_t=\frac{2\sigma^2}{\hbar}Xt
       +\sigma B_t^{\mathrm{aux}},
\end{equation}
where $B_t^{\mathrm{aux}}$ is a standard Wiener process independent
of $X$. This equivalence holds for \emph{complete histories}, not
just for the record value at one time. For each fixed $X=Q$,
the successive increments of $\eta_t$ have mean
$(2\sigma^2Q/\hbar)\,\Delta t$ and variance $\sigma^2\Delta t$.
The ratio of their Gaussian probabilities to those of the
zero-drift reference increments is
$\exp[2Q\Delta\eta/\hbar-2\sigma^2Q^2\Delta t/\hbar^2]$.
Multiplying these ratios over successive intervals gives exactly
$W_t(Q)$, the weight in Eq.~\eqref{nr:eq:weight-martingale}.
Averaging over $Q$ with density $\pi_0(Q)$ gives $N_t$, as in
Eq.~\eqref{nr:eq:physical-law}. The variable
$X$ is only a device for describing this mixture of record laws;
it is not a postulated real-space particle trajectory.

\paragraph{Step 6. Why a single apparatus channel is eventually selected:}
For a given record, the normalized conditional density of the
pointer position is
\begin{equation}\label{nr:eq:posterior}
 \pi_t(Q\mid\eta_t)=\frac{\pi_0(Q)}{N_t}
 \exp\!\left(\frac{2\eta_tQ}{\hbar}
                    -\frac{2\sigma^2tQ^2}{\hbar^2}\right).
\end{equation}
It is also the conditional density of the auxiliary variable $X$
given the record. Completing the square in the exponent shows that
this is the initial density $\pi_0(Q)$ multiplied by a Gaussian
likelihood centred at
\begin{equation}\label{nr:eq:pointer-estimator}
 \widehat Q_t=\frac{\hbar\eta_t}{2\sigma^2t},
 \qquad \text{with likelihood variance }\
 \frac{\hbar^2}{4\sigma^2t}.
\end{equation}
As $t$ increases, this likelihood becomes narrower. Furthermore,
Eq.~\eqref{nr:eq:record-model} gives
\begin{equation}\label{nr:eq:record-limit}
 \boxed{\quad
 \widehat Q_t=X+\frac{\hbar B_t^{\mathrm{aux}}}{2\sigma t}
 \ \longrightarrow\ X\quad\text{almost surely},
 \quad}
\end{equation}
because $B_t^{\mathrm{aux}}/t\to0$ almost surely. In other
words, a long record identifies the pointer position associated
with its statistical mixture component. For packets supported
in distinct macroscopic regions $R_a$, the conditional mass
$\int_{R_a}\pi_t(Q\mid\eta_t)\,\dd Q$ therefore approaches one
for the region containing $X$ and zero for the others,
provided the region boundaries have zero initial probability.

\begin{proposition}[Selection of a stable apparatus channel]
\label{nr:prop:selection}
Suppose the pointer packets in Eq.~\eqref{nr:eq:entangled} are
normalized and supported in mutually disjoint regions $R_a$,
whose boundaries have zero initial probability, and that the
pointer is stable while the record accumulates. Under the
stochastic law~\eqref{nr:eq:physical-law}, with $\sigma>0$, there is
almost surely a unique channel $a$ for which $p_a(t)\to1$, while
all other channel probabilities tend to zero. The probability
of that channel is $|c_a|^2$.
\end{proposition}

\noindent\emph{Reason.}
The Gaussian likelihood in Eq.~\eqref{nr:eq:posterior} localizes
around $X$, by Eq.~\eqref{nr:eq:record-limit}. Hence the channel
containing $X$ is selected. From the initial density and the
disjoint supports,
\begin{equation}\label{nr:eq:born-channel}
 \Pr(X\in R_a)=\int_{R_a}\pi_0(Q)\,\dd Q=|c_a|^2.
\end{equation}
These are the Born probabilities. The argument uses gradual
conditioning on a stochastic history, not an instantaneous
projection of the entangled state.\hfill$\square$

This result concerns selection of an \emph{apparatus channel},
not convergence to a normalizable exact position eigenvector.
Actual apparatus records have finite resolution and duration;
the ideal limit shows why competing macroscopic channel
probabilities can become negligible.

\subsection{Interpretation of the conditional state}
\label{nr:sec:meaning}
The distinction between standard conditional measurement theory
and our proposal is ontological. We hypothesize that an individual
stochastic imaginary-coordinate history is physically realized.
Through the apparatus coupling it determines a record, which may be
calibrated, for example, by the growing estimator
$\hbar\eta_t/(2\sigma^2t)$. The imaginary momentum 
displacement \(\eta_t\) is a stochastic variable, distinct from the observable 
pointer position \(Q\). Its evolution changes the relative amplitudes of the
 different pointer states and, through progressive localization, leads to
  a definite pointer reading in the ideal limit.

The three steps must be kept separate. The von Neumann Hamiltonian
\emph{creates} the entangled superposition. The stochastic
complex-coordinate process \emph{changes relative conditional
weights} while respecting total probability. The realized history
and the stability of the apparatus \emph{resolve} one macroscopic
record. At no stage do we prescribe
$\Psi\mapsto\Pi_a\Psi/\|\Pi_a\Psi\|$ as an additional physical
law. The projective expression is obtained only as a description
conditional on an asymptotically distinguished result.

At each observation time the record-labelled amplitudes define an
isometric embedding, since Eq.~\eqref{nr:eq:completeness} gives
$\EE_{\QQ}\|M_t\Psi_0\|^2=\|\Psi_0\|^2$. Such an embedding
can be extended to a unitary transformation on a suitably enlarged
Hilbert space, as in quantum-instrument theory
\cite{DaviesLewis1970,Ozawa1984}. The proposed additional physical content is the actuality of the stochastic
history and its connection to the imaginary part of a complexified
wave-function argument. A unitary completion of the record-labelled
transformation does not itself select a particular record.

Our record law uses the conventional Hilbert-space probability
assignment for the full instrument. Consequently we have 
\emph{not} derived the Born rule from complexification alone.
What the calculation demonstrates is that one can obtain the
usual Born-weighted branch-selection effect \emph{without an
independently postulated dynamical collapse}. Whether a particular
microscopic stochastic law is preferred by nature, and whether it
has experimentally distinguishable consequences, are separate
questions for the proposed physical theory.

\subsection{Generality and limitations of the pointer model}
\label{nr:sec:scope}
The pointer, rather than the microscopic observable, must remain
sufficiently stable during final readout. A more general interaction
may produce a state of the form
$\sum_a|\chi_a\rangle|\varphi_a\rangle$ rather than
Eq.~\eqref{nr:eq:entangled}; the same record argument then yields
channel weights $\|\chi_a\|^2$, provided the apparatus
packets are distinguishable and stable. A treatment of arbitrary,
time-dependent apparatus dynamics is beyond the present model.

The complete closed system--apparatus combination is taken to
evolve unitarily throughout the measuring interaction. The
interaction correlates stochastic variables with distinguishable
apparatus records. The localization filter~\eqref{nr:eq:Mt}
describes the evolution conditioned on a particular
record, rather than a breakdown of the underlying
unitary dynamics. No independent projection
postulate is introduced.

Finally, ordinary quantum filtering already yields conditional
localization and unitary dilations \cite{Belavkin1992,JacobsSteck2006,
Bouten2007}. What is proposed here is a \emph{new physical
interpretation and possible underlying dynamics} for those
mathematical structures, not a claim to have invented the
filtering equations. Its distinct physical significance will
ultimately depend on a principled microscopic law for stochastic
complex coordinates and experimentally testable consequences.

\section{Relativistic formulation}\label{sec:relativistic}

\subsection{Detector rest frame and apparatus channels}
\label{rel:sec:superposition}
Let a unitary system--apparatus interaction correlate alternative
system states $|s_a\rangle$ with macroscopically distinguishable
apparatus channels $|D_a\rangle$. In the relativistic detector notation, the analogue of
Eq.~\eqref{nr:eq:entangled} is
\begin{equation}\label{rel:eq:entangled}
 |\Psi\rangle=\sum_a c_a|s_a\rangle|D_a\rangle,
 \qquad\sum_a|c_a|^2=1.
\end{equation}
For clarity we take the system and apparatus channels to be
orthonormal and the set of outcomes finite. The apparatus has a
specified local rest frame with four-velocity $u^\mu$ and stable
pointer positions $\boldsymbol q_a$ in that frame. Their differences
are macroscopic and experimentally distinguishable.

An effective von Neumann interaction
$\hat H_{\rm int}(\tau)=g(\tau)\hat A\otimes\hat P$ can generate these
correlations in the apparatus rest frame, with $\hat P$ the momentum
operator canonically conjugate to pointer position $\hat Q$. This rest-frame Hamiltonian is an
idealized detector coupling, not itself a manifestly covariant
fundamental interaction. We concentrate on the subsequent readout:
the macroscopic pointer channels are assumed to remain distinguishable
throughout its duration. No restriction on the commutator of the
microscopic observable $\hat A$ with its free Hamiltonian is needed
for this idealized final readout model.

\subsection{Covariant imaginary spacetime displacements}
\label{rel:sec:covariance}
Our universal hypothesis concerns all arguments of the
system--apparatus wave function, not only those associated with
the observed pointer. To exhibit a relativistically consistent
realization, we now consider one spacetime argument in a specified
detector frame. Its real part is not assigned an additional
Brownian trajectory. With $g_{\mu\nu}={\rm diag}(1,-1,-1,-1)$ and
$u_\mu u^\mu=c^2$, write
\begin{equation}\label{rel:eq:z}
 z^\mu=x^\mu+i\xi^\mu,
 \qquad u_\mu\xi^\mu=0.
\end{equation}
The orthogonality condition says that in the physical rest frame
specified by $u^\mu$ the imaginary displacement is spatial.
Introduce proper time $\tau$ along the apparatus and three
spacelike unit four-vectors $e_j^\mu$ ($j=1,2,3$) forming an
orthonormal spatial triad perpendicular to $u^\mu$:
$u_\mu e_j^\mu=0$ and $e_j\cdot e_k=-\delta_{jk}$.
In the apparatus rest frame these are
$e_1^\mu=(0,1,0,0)$, $e_2^\mu=(0,0,1,0)$, and
$e_3^\mu=(0,0,0,1)$. A simple Gaussian realization is
\begin{equation}\label{rel:eq:xi}
 \xi^\mu_\tau=\sigma_x\sum_{j=1}^3e_j^\mu B^j_\tau,
 \qquad
 \EE_{\QQ}[\dd\xi^\mu_\tau\dd\xi^\nu_\tau]
 =\sigma_x^2\left(
 \frac{u^\mu u^\nu}{c^2}-g^{\mu\nu}\right)\dd\tau.
\end{equation}
Here $B^j_\tau$ are independent standard Wiener processes under
the reference law $\QQ$, and $\sigma_x$ has units of length per square root of time. The
covariance is positive semidefinite and transforms as a tensor
when $u^\mu$ and the apparatus are transformed. It is not a
nonzero Lorentz-invariant Gaussian law without an apparatus
four-velocity.

For example, in one spatial direction an imaginary displacement
$\xi^\mu=(cS,Y)$ has $S=0$ in the apparatus rest frame. A boost
at speed $v$ gives
\begin{equation}\label{rel:eq:boost}
 Y'=\gamma Y,\qquad S'=-\frac{v}{c^2}Y',
 \qquad \gamma=(1-v^2/c^2)^{-1/2}.
\end{equation}
Thus imaginary time appears in the boosted description, but is
fully determined by the original imaginary spatial process.
No independent temporal Wiener process is introduced.
The real spacetime coordinate is not thereby made stochastic.
Neither $\xi^\mu$ nor its Brownian paths represent a particle
worldline or superluminal motion; the proposal instead attributes
physical significance to stochastic imaginary components of
quantum-amplitude arguments. The detector four-velocity used here
specifies this \emph{example} of a covariant law, not a universal
preferred frame or a unique stochastic covariance for every system.

\subsection{Complex momentum and Lorentz-scalar channel weights}
\label{rel:sec:pointer}
For the relativistic apparatus we retain the same operational
choice of pointer position as in Sec.~\ref{nr:sec:stochastic}.
Accordingly, we analytically continue its conjugate momentum
argument, now using the three spatial directions defined by the
apparatus rest frame.
In the apparatus rest frame, if $\widehat\varphi(\boldsymbol P)$ is
the momentum-space pointer amplitude, then

\begin{equation}\label{rel:eq:translate}
 \widehat\varphi(\boldsymbol P+i\boldsymbol\eta)
 =\mathcal F\!\left[
       e^{\boldsymbol\eta\cdot\boldsymbol Q/\hbar}
       \varphi(\boldsymbol Q)\right]
       (\boldsymbol P).
\end{equation}
This follows directly from the Fourier transform. An imaginary
momentum displacement changes the \emph{relative magnitudes}
of the pointer alternatives, rather than merely their phases.
For analytic wave packets the equation is literal; the
probability-preserving compensated transformation below is
well-defined on a broader domain.

We assume, for simplicity, that the stochastic
imaginary momentum displacement is driven by
the same three independent Wiener processes
already introduced for the imaginary coordinate
displacement. Using the spatial triad introduced in the preceding section,
we write
\begin{equation}\label{rel:eq:eta}
\eta^\mu_\tau
 = \sigma_p \sum_{j=1}^{3} e_j^\mu B^j_\tau,
\end{equation}
where $\sigma_p$ determines the strength of the
momentum fluctuations. In the rest frame of the apparatus, the three
spatial components $\boldsymbol{\eta}_\tau$
are independent Gaussian variables, each with
zero mean and variance $\sigma_p^2\tau$.

The assumption that the imaginary spacetime-coordinate
and four-momentum displacements are driven by the
same Wiener processes is made for simplicity; it
does not follow from Lorentz covariance. Both
$\xi^\mu_\tau$ and $\eta^\mu_\tau$ transform as
four-vectors. Under a Lorentz boost, their spatial
and temporal components become correlated, without
the introduction of additional stochastic variables.

Let $q_a^\mu$ denote the spacelike four-displacement of
pointer channel $a$ from a detector reference point, with
$u_\mu q_a^\mu=0$. In the rest frame
$q_a^\mu=(0,\boldsymbol q_a)$. Its squared spatial separation
is $|\boldsymbol q_a|^2=-q_{a\mu}q_a^\mu$. The compensated
stochastic amplitude factor of that channel is
\begin{equation}\label{rel:eq:f}
 \boxed{\quad
 f_a(\tau)=\exp\!\left[-\frac{\eta_{\tau\mu}q_a^\mu}{\hbar}
     +\frac{\sigma_p^2\tau}{\hbar^2}
          q_{a\mu}q_a^\mu\right].
 \quad}
\end{equation}
In the apparatus rest frame this is exactly
$\exp[\boldsymbol\eta_\tau\cdot\boldsymbol q_a/\hbar
       -\sigma_p^2\tau|\boldsymbol q_a|^2/\hbar^2]$.
Both contractions in Eq.~\eqref{rel:eq:f} are Lorentz scalars.
The same physical apparatus history therefore receives the
same branch weights in every inertial frame, provided all
apparatus data are transformed together.

Gaussian averaging gives
\begin{equation}\label{rel:eq:normalized}
 \boxed{\quad \EE_{\QQ}[f_a(\tau)^2]=1.\quad}
\end{equation}
Equation~\eqref{rel:eq:normalized} expresses the
preservation of probability. For an individual
stochastic history, the relative amplitudes of
the apparatus channels change, and the total squared amplitude is
$N_\tau=\sum_a |c_a|^2 f_a(\tau)^2$.
Although $N_\tau$ need not equal unity for an
individual history, Eq.~\eqref{rel:eq:normalized}
ensures that $\EE_{\QQ}[N_\tau]=1$.
Thus probability is preserved when all possible
stochastic histories are taken into account.
The normalized probabilities for individual
records are considered in the next section.

\subsection{Relativistic record probabilities and channel selection}
\label{rel:sec:selection}
The unnormalized state conditional on a stochastic history is
\begin{equation}\label{rel:eq:conditional}
 |\widetilde\Psi_\tau\rangle
 =\sum_a c_af_a(\tau)|s_a\rangle|D_a\rangle.
\end{equation}
We now make the proposed physical interpretation explicit.
An individual imaginary-coordinate history is realized in each
experimental run, and the actual detector record is calibrated
from that history. Its probability law is the ordinary norm
probability of the complete record-labelled amplitude. Let 
$\FF_\tau$ denote the sigma-algebra generated by the
stochastic record up to proper time $\tau$. Then
\begin{equation}\label{rel:eq:measure}
 \left.\frac{\dd\PP_{\Psi}}{\dd\QQ}\right|_{\FF_\tau}
 =N_\tau,\qquad
 N_\tau=\sum_a|c_a|^2 f_a(\tau)^2.
\end{equation}
Equation~\eqref{rel:eq:measure} assigns probabilities to stochastic
record histories. The compensating term in the exponent of
$f_a(\tau)$ ensures that its square is a martingale: averaging
over any subsequent Gaussian Wiener increment cancels the
corresponding compensating term. Hence
\begin{equation}
 \EE_{\QQ}\!\left[f_a(\tau)^2\mid\FF_s\right]
 =f_a(s)^2,\qquad \tau>s.
\end{equation}
Since $N_\tau$ is a weighted sum of these martingales and
$N_0=1$, the record probabilities remain normalized and
consistent as monitoring continues.

For a particular record, channel $a$ has unnormalized
probability weight $|c_a|^2 f_a(\tau)^2$. Dividing by the
total record weight $N_\tau$ gives the conditional probability of channel $a$:
\begin{equation}\label{rel:eq:pa}
 \boxed{\quad
 p_a(\tau)=\frac{|c_a|^2f_a(\tau)^2}
                      {\sum_b|c_b|^2f_b(\tau)^2}.
 \quad}
\end{equation}
At finite times multiple branches generally remain nonzero.
For stable and distinct pointer positions, however, the
accumulating record distinguishes the branches.

\begin{proposition}[Asymptotic selection of a detector record]
\label{rel:prop:select}
Suppose there are finitely many orthogonal apparatus channels,
with distinct constant pointer positions $\boldsymbol q_a$
in the apparatus rest frame, and $\sigma_p>0$. Assume the
stochastic histories are physically realized with probability
law~\eqref{rel:eq:measure}. Then, almost surely, the conditional
probability of one channel tends to unity and those of the
others tend to zero. The probability of the selected channel
$a$ is $|c_a|^2$.
\end{proposition}
\noindent\emph{Explanation.}
Completing the Gaussian square shows that the physical
record law is a mixture: with probability $|c_a|^2$ the
rest-frame record has the statistics
\begin{equation}\label{rel:eq:record}
 \boldsymbol\eta_\tau
 =\frac{2\sigma_p^2}{\hbar}\boldsymbol q_a\tau
   +\sigma_p\boldsymbol B^{\mathrm{aux}}_\tau.
\end{equation}
The label $a$ is an auxiliary draw with probabilities
$|c_a|^2$ in this equivalent representation of the record law,
not a preselected physical branch or an additional projection.
Here $\boldsymbol B^{\mathrm{aux}}_\tau$ is a Wiener process in
this auxiliary mixture representation, independent of the
statistical channel label and distinct from the reference-law
Wiener process. Since
$\boldsymbol B^{\mathrm{aux}}_\tau/\tau\to0$
almost surely, the calibrated record converges to
\begin{equation}\label{rel:eq:limit}
 \boxed{\quad
 \lim_{\tau\to\infty}
 \frac{\hbar\boldsymbol\eta_\tau}{2\sigma_p^2\tau}
 =\boldsymbol q_a
 \quad\text{for one channel }a.
 \quad}
\end{equation}
Distinct pointer positions therefore become distinguishable
with arbitrarily high confidence, and Eq.~\eqref{rel:eq:pa}
concentrates on that channel. Because the mixture weights are
$|c_a|^2$, its probability is the original Born weight.
No term of Eq.~\eqref{rel:eq:entangled} was deleted by an
instantaneous projection. Selection here means asymptotic
dominance of one \emph{conditional} apparatus channel for
a realized stochastic history.

The result assumes a set of stable, distinguishable pointer
channels during the readout, not any special commutation
relation for the microscopic observable. In the relativistic
setting, the record is attached to the apparatus worldtube
and the accumulation parameter is its proper time, not the
coordinate time of a chosen inertial observer.

\subsection{Free Dirac states and relativistic locality}
\label{rel:sec:scope}
For the relativistic microscopic system we adopt the free
Dirac equation on real spacetime,
\begin{equation}\label{rel:eq:dirac}
 (i\hbar c\gamma^\mu\partial_\mu-mc^2)\psi_D=0,
 \qquad j^\mu=c\overline\psi_D\gamma^\mu\psi_D.
\end{equation}
The current is conserved and its density on a future-directed
spacelike Cauchy surface is nonnegative. In an inertial frame
$j^0=c\psi_D^\dagger\psi_D\geq0$. These statements hold
for positive- and negative-frequency solutions. The
\emph{one-particle} illustration used here is restricted to
the positive-energy sector, which is stable under free
evolution and proper orthochronous Lorentz transformations.
We do not use Dirac's historical filled-negative-energy-sea
picture. In modern quantum field theory, negative-frequency
modes enter the antiparticle sector; pair creation requires
the quantized field, not the free one-particle theory
\cite{Dirac1928}.

The complex spacetime argument $x^\mu+i\xi^\mu$ can be
introduced in free Dirac wave packets with suitably
restricted momentum support. Indeed, the plane-wave factor
acquires $\exp(p_\mu\xi^\mu/\hbar)$, a Lorentz scalar.
This observation is a kinematic consistency check; it does
\emph{not} imply that a free spinor undergoes a physical
measurement by off-axis evaluation. Our hypothesis allows
stochastic complexification throughout the complete state,
while the particular apparatus-coupled displacement studied
above supplies a \emph{conditional record weighting}.
The underlying unitary evolution of the closed system is
retained in either case.

Lorentz covariance of Eqs.~\eqref{rel:eq:xi} and \eqref{rel:eq:f}
is not, by itself, a proof of relativistic causality.
A full field-theoretic detector model must use local
system--probe interactions and respect microcausality.
For a nonselective local instrument $\{K_r\}$ in region
$\mathcal O_A$, a spacelike separated observable $B$ in
$\mathcal O_B$ cannot be signalled to if
$[K_r,B]=0$ and $\int K_r^\dagger K_r\,\dd r=I$:
\begin{equation}\label{rel:eq:nosignal}
 \tr\!\left[B\int K_r\rho K_r^\dagger\,\dd r\right]
 =\tr(\rho B).
\end{equation}
This is a \emph{requirement} for the local relativistic
completion, not a property automatically derived from our
ideal apparatus filter \cite{FewsterVerch2020}.

The physical timelike four-velocity $u^\mu$ is supplied
by the apparatus. Transforming it with the detector does
not posit a universal preferred inertial frame, but a
universal law in situations without a detector still
requires a specification of the relevant physical
timelike structure. We have not constructed a full
interacting Fock-space theory, nor proved frame-independent
joint outcome statistics for multiple spacelike-separated
detectors. These are necessary tasks for a complete
relativistic theory.

\section{Discussion and conclusions}\label{sec:conclusions}
The proposed stochastic complexification concerns the complete
system--apparatus wave function. Only the imaginary components of its
arguments are stochastic; the real position and momentum variables
are not assigned random trajectories. We concentrate on the pointer's
conjugate momentum because any measurable observable can, in principle,
be correlated with distinguishable pointer positions. An imaginary
momentum displacement then produces real, record-dependent weights
for those positions.

Complex quantities already have observable consequences in quantum
mechanics: the wave function itself is complex, and relative phases
produce interference fringes, although an overall phase is unobservable.
Our proposal extends the complex structure from the values of the wave
function to its arguments. This analogy illustrates how imaginary
quantities can have observable consequences; it does not establish the
physical reality of stochastic imaginary components. Their actuality
and their connection with individual apparatus records are additional
hypotheses of the proposal.

The von Neumann interaction produces an entangled system--apparatus
state. The compensated stochastic factors describe its conditional
weights, and the norm-consistent record law yields asymptotic selection
of one stable, distinguishable pointer channel with its Born probability.
No independent instantaneous projection law is imposed. The resulting
conditional localization and Born probabilities are familiar from
quantum measurement theory; the proposed novelty is a possible physical
origin for these results. The record-labelled isometric construction
admits a unitary completion, while unitary evolution of the complete
closed system remains a foundational requirement, including during
measurement.

In the relativistic extension, imaginary temporal components arise
through Lorentz transformation of spatial fluctuations in the detector
rest frame. The covariance and channel weights transform covariantly
with the detector four-velocity. These results concern an idealized
apparatus and do not yet constitute a complete local, interacting
quantum field theory.

\appendix

\section{One-dimensional Gaussian normalization and record probabilities}
\label{nr:app:statistics}
For readers unfamiliar with stochastic methods, it suffices to
know that if $B_t$ is a standard Wiener process, then
$\eta_t=\sigma B_t$ is Gaussian with mean zero and variance
$\sigma^2t$. Consequently
\begin{equation}\label{nr:eq:gaussian}
 \mu_t(\dd\eta)=\frac{1}{\sqrt{2\pi\sigma^2t}}
 e^{-\eta^2/(2\sigma^2t)}\,\dd\eta.
\end{equation}
Multiplying this density by the squared exponential weight in
Eq.~\eqref{nr:eq:Mt}, at a fixed pointer position $Q$, gives
\begin{equation}\label{nr:eq:completed}
 \begin{split}
 &e^{2\eta Q/\hbar-2\sigma^2tQ^2/\hbar^2}
 \mu_t(\dd\eta)\\
 &\qquad=\frac{1}{\sqrt{2\pi\sigma^2t}}
 \exp\!\left[-\frac{(\eta-2\sigma^2tQ/\hbar)^2}
                        {2\sigma^2t}\right]\dd\eta.
 \end{split}
\end{equation}
The expression on the right integrates to one. This proves
Eq.~\eqref{nr:eq:completeness} and shows why the compensating
quadratic term is needed. It also gives the physical distribution
of the record as a mixture of Gaussians, one for each possible
initial pointer position, weighted by its initial Born density.

The words \emph{quantum instrument} refer to a rule that assigns
both outcome probabilities and conditional states. In this model,
for a record interval $E$, its unnormalized output is
\begin{equation}\label{nr:eq:instrument}
 \mathcal I_t(E)(\rho)=
 \int_E M_t(\eta)\rho M_t(\eta)^\dagger
 \mu_t(\dd\eta).
\end{equation}
The probability of $E$ is $\tr\mathcal I_t(E)(\rho)$;
the conditional state is this operator divided by its trace.
Completeness makes the total probability equal to one but does
not imply that the unread apparatus state is unchanged.

\section{Three-dimensional Gaussian normalization}
\label{rel:app:gaussian}
For readers unfamiliar with Gaussian probability, let
$\boldsymbol\eta_\tau$ be a three-dimensional Gaussian
vector with mean zero and independent component variances
$\sigma_p^2\tau$ under $\QQ$. For a fixed pointer position
$\boldsymbol q$, define
\begin{equation}\label{rel:eq:app-factor}
 f(\boldsymbol\eta_\tau,\boldsymbol q)
 =\exp\!\left(\frac{\boldsymbol\eta_\tau\cdot
                \boldsymbol q}{\hbar}
     -\frac{\sigma_p^2\tau|\boldsymbol q|^2}{\hbar^2}\right).
\end{equation}
Completing the square gives
\begin{equation}\label{rel:eq:app-gaussian}
 \begin{aligned}
 &f(\boldsymbol\eta,\boldsymbol q)^2
  \frac{e^{-|\boldsymbol\eta|^2/(2\sigma_p^2\tau)}}
       {(2\pi\sigma_p^2\tau)^{3/2}}\,\dd^3\eta\\
 &\qquad=\frac{\exp[-|\boldsymbol\eta-
           2\sigma_p^2\tau\boldsymbol q/\hbar|^2/
           (2\sigma_p^2\tau)]}
          {(2\pi\sigma_p^2\tau)^{3/2}}\,\dd^3\eta.
 \end{aligned}
\end{equation}
The last expression is a normalized Gaussian density;
its integral is one. Thus $\EE_{\QQ}[f^2]=1$ and the
compensation is exactly what makes all record
probabilities sum to one. The unnormalized conditional
state is not separately normalized for each reading.

\section*{Declarations}
\noindent\textbf{Data availability.} No experimental data were used in this theoretical study.\\
\textbf{Competing interests and funding.} None.\\
\textbf{Use of AI tools.} Language editing, organization, and mathematical
 drafting were assisted by OpenAI ChatGPT; the scientific ideas and
 arguments remain the responsibility of the authors.


\begin{thebibliography}{99}
\bibitem{vonNeumann1932} J. von Neumann,
\emph{Mathematische Grundlagen der Quantenmechanik}
(Springer, Berlin, 1932).
\bibitem{Nelson1966} E. Nelson,
``Derivation of the Schr\"odinger equation from Newtonian mechanics,''
\emph{Phys. Rev.} \textbf{150}, 1079--1085 (1966).
\bibitem{DaviesLewis1970} E. B. Davies and J. T. Lewis,
``An operational approach to quantum probability,''
\emph{Commun. Math. Phys.} \textbf{17}, 239--260 (1970).
\bibitem{Ozawa1984} M. Ozawa,
``Quantum measuring processes of continuous observables,''
\emph{J. Math. Phys.} \textbf{25}, 79--87 (1984).
\bibitem{Belavkin1992} V. P. Belavkin,
``Quantum stochastic calculus and quantum nonlinear filtering,''
\emph{J. Multivar. Anal.} \textbf{42}, 171--201 (1992).
\bibitem{JacobsSteck2006} K. Jacobs and D. A. Steck,
``A straightforward introduction to continuous quantum measurement,''
\emph{Contemp. Phys.} \textbf{47}, 279--303 (2006).
\bibitem{Bouten2007} L. Bouten, R. van Handel, and M. R. James,
``An introduction to quantum filtering,''
\emph{SIAM J. Control Optim.} \textbf{46}, 2199--2241 (2007).
\bibitem{Dirac1928} P. A. M. Dirac,
``The quantum theory of the electron,''
\emph{Proc. R. Soc. Lond. A} \textbf{117}, 610--624 (1928).
\bibitem{FewsterVerch2020} C. J. Fewster and R. Verch,
``Quantum fields and local measurements,''
\emph{Commun. Math. Phys.} \textbf{378}, 851--889 (2020).
\end{thebibliography}
\end{document}